\documentclass{egpubl}
\preprint
\usepackage[T1]{fontenc}
\usepackage{dfadobe}
\usepackage{graphicx}
\usepackage{cite}
\usepackage{booktabs,array,arydshln,multirow}
\usepackage{dblfloatfix,capt-of}
\usepackage{amsmath,amssymb,verbatim}
\ifdefined\pdfminorversion\pdfminorversion=7\fi
\ifdefined\pdfsuppressptexinfo\pdfsuppressptexinfo=15\fi
\usepackage[hidelinks]{hyperref}
\hypersetup{pdfsubject={Preprint}}
\title[GS-Filter]{GS-Filter: Neural Filtering for Anti-Aliased 3D Gaussian Splatting}

\author[Dongwei Ye et al.]{%
  Dongwei Ye, Letian Huang, Yanwen Guo, yuanqi Li, and Jie Guo\\
  Nanjing University\\
  \href{mailto:dongweiye@smail.nju.edu.cn}{\nolinkurl{dongweiye@smail.nju.edu.cn}}, 
  \href{mailto:lthuang@smail.nju.edu.cn}{\nolinkurl{lthuang@smail.nju.edu.cn}}, 
  \href{mailto:ywguo@nju.edu.cn}{\nolinkurl{ywguo@nju.edu.cn}}\\
  \href{mailto:yuanqili@nju.edu.cn}{\nolinkurl{yuanqili@nju.edu.cn}}, 
  \href{mailto:guojie@nju.edu.cn}{\nolinkurl{guojie@nju.edu.cn}}}

\begin{document}
\setlength{\titlespace}{-34pt}
\teaser{
\centering
  \includegraphics[page=1,width=1\linewidth]{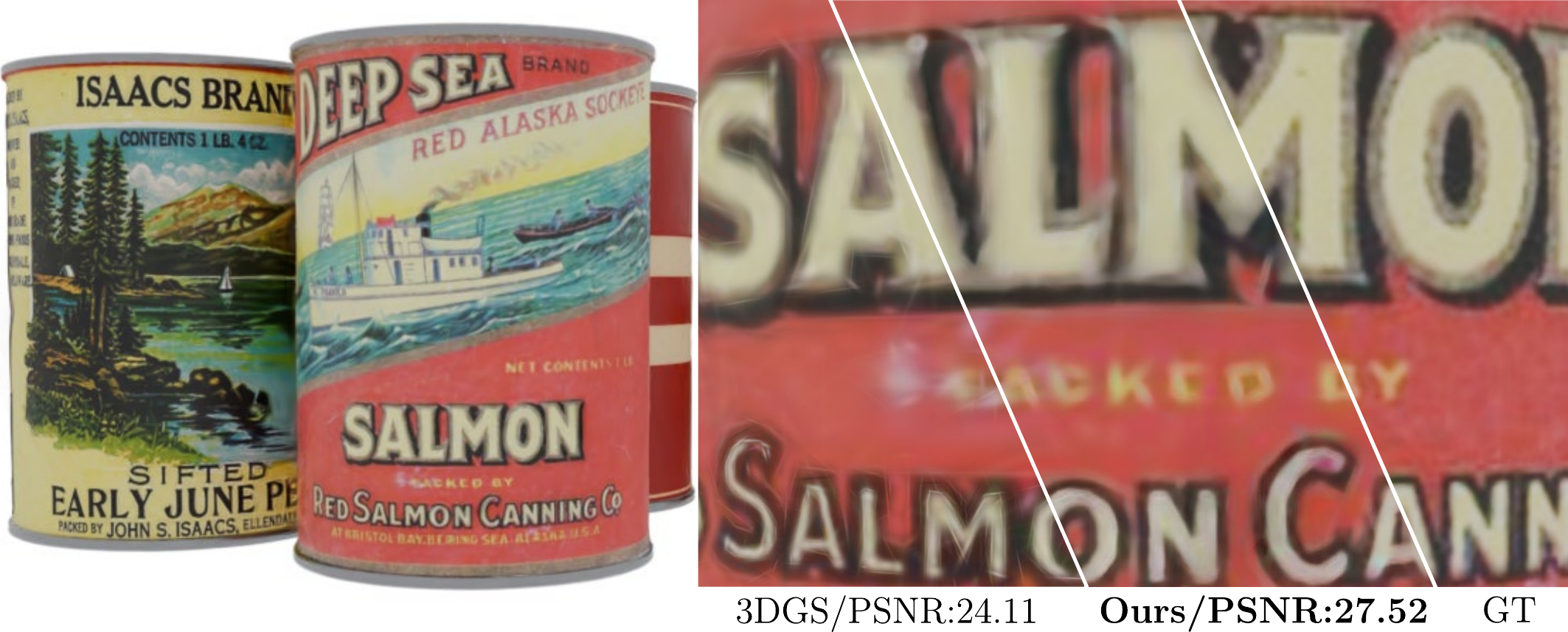}
  \caption{We propose GS-Filter as a post-processing module to eliminate needle-like artifacts and recover missing details in 3DGS renderings. It is clear that the original 3DGS produces significant needle-like artifacts at the boundaries of text when viewed at close range. Our approach successfully mitigates these issues, resulting in much sharper edges and a marked improvement in visual fidelity.}
  \label{fig:teaser}
}
\maketitle

\begin{abstract}
3D Gaussian Splatting (3DGS) has revolutionized 3D reconstruction and real-time rendering. However, it remains prone to prominent needle-like artifacts when the sampling frequency shifts, particularly during changes in focal length or camera distance. While existing solutions mitigate such artifacts by imposing constraints on Gaussians' scale during optimization, they often lead to over-blurring and a loss of fine-grained details. To address this, we propose GS-Filter, a lightweight, screen-space neural filter for 3DGS, which is not only plug-and-play but also orthogonal to existing 3DGS anti-aliasing frameworks. Inspired by post-processing techniques (e.g., denoising and anti-aliasing) in real-time rendering, GS-Filter employs a small U-Net backbone to learn the residuals between 3DGS's rendered images and reference images. To fully exploit the neural filtering capability, we introduce an entropy map as an auxiliary input to characterize the anisotropy of the Gaussians. Furthermore, the entropy map serves as a weight mask within the loss function, enabling the model to effectively identify and target salient artifacts. Through these designs, GS-Filter successfully learns to suppress 3DGS's needle-like artifacts while recovering high-fidelity features. To train the network, we construct a large-scale synthetic dataset encompassing diverse scenarios with inadequate geometric and textural reconstruction. Benchmark evaluations demonstrate improved rendering quality, with neural filtering taking approximately 1.5~ms at $800\times800$ and 2.9~ms at $1920\times1080$ on an NVIDIA RTX 4090 GPU.
\end{abstract}

\section{Introduction}
\label{sec:intro}

In recent years, neural rendering has made significant strides in the field of 3D reconstruction. Methods such as Neural Radiance Fields (NeRF)~\cite{mildenhall2021nerf} and 3D Gaussian Splatting (3DGS)~\cite{kerbl20233d} have enabled high-quality reconstruction and novel view synthesis (NVS). As an implicit representation, NeRF primarily utilizes a Multi-Layer Perceptron (MLP) to store the scene and achieves fine-grained spatial representation through dense volumetric sampling along rays during rendering. In contrast, 3DGS reconstructs scenes using a set of 3D Gaussians with specific attributes and leverages GPU-accelerated rasterization to achieve efficient, real-time rendering.

While 3DGS offers short training times and high rendering speeds and achieves impressive results in NVS, it remains prone to specific artifacts. Specifically, when the camera view deviates from the training distribution, such as during close-ups or when the field of view (FOV) is narrowed, 3DGS produces prominent needle-like artifacts that severely degrade visual fidelity. Prior works, such as Mip-Splatting~\cite{mip_gs}, have attributed the root cause to the absence of 3D frequency constraints during the projection process and an over-reliance on 2D dilation filters. Although various methods~\cite{liang2024analytic} have been proposed to mitigate this, most rely on imposing scale constraints on Gaussians during optimization to suppress the formation of needle-like shapes. Consequently, these methods necessitate retraining the entire scene and often result in over-blurred renderings that sacrifice fine-grained details.

In this work, we present GS-Filter, a lightweight screen-space neural filter designed to eliminate needle-like artifacts from 3DGS renderings. As a plug-and-play post-processing module, GS-Filter is orthogonal to existing anti-aliasing methods~\cite{mip_gs, liang2024analytic, huang2025spectral}, allowing the filtering framework to be integrated into different 3DGS pipelines. On an NVIDIA RTX 4090 GPU, neural filtering takes approximately 1.5~ms at $800\times800$ resolution and 2.9~ms at $1920\times1080$ resolution; the additional cost of generating auxiliary feature maps is reported separately in Sec.~S2 of the supplementary material.

Inspired by the success of neural post-processing in real-time rendering (e.g., denoising and super-resolution)~\cite{bako2017kernel, afra2019open}, we employ a U-Net~\cite{ronneberger2015u} backbone with reduced channels per layer to minimize computational overhead~\cite{afra2019open}. To guide the network in learning the relationship between rendered images and needle-like artifacts, we introduce an entropy map that characterizes the anisotropy of the Gaussians~\cite{huang2025spectral}. Furthermore, this entropy map is utilized to generate a weight mask for the loss function, encouraging the network to prioritize the restoration of regions affected by artifacts. With these designs, our network effectively learns to suppress 3DGS artifacts while recovering authentic geometric and textural details.

Furthermore, to train our network, we construct a dataset consisting of over 100 synthetic scenes. For each scene, we utilize diverse camera trajectories to render more than 200 images, covering various cases of insufficient reconstruction caused by high-frequency textures and complex geometries. This ensures the network can learn the diversity of needle-like artifacts and generalize across various scenarios.

In summary, our key contributions are as follows:
\begin{itemize}
    \item We propose \textbf{GS-Filter}, the first post-processing method to eliminate needle-like artifacts in 3DGS rendering via a lightweight neural network, which can be integrated into different 3DGS pipelines.
    \item Our method incorporates auxiliary feature maps to localize artifacts, enabling more effective artifact suppression and detail restoration.
    \item We construct a comprehensive dataset comprising over 20,000 images with diverse geometries and textures to facilitate network training.
\end{itemize}

\section{Related work}
\label{sec:related_work}

In this section, we briefly review anti-aliasing approaches for 3DGS, detail enhancement for 3DGS, and also discuss various screen-space post-processing techniques widely used in traditional real-time rendering.

\noindent\textbf{Anti-aliasing in 3D Gaussian splatting.} 3DGS~\cite{kerbl20233d} models 3D scenes with efficient Gaussian primitives, enabling fast reconstruction and real-time rendering. However, it remains challenging to render novel views without any artifacts. To mitigate needle-like artifacts when zooming in, Mip-Splatting~\cite{mip_gs} proposes a 3D smoothing filter that constrains the size of the 3D Gaussian primitives. Analytic-Splatting~\cite{liang2024analytic} further substitutes analytic integration for the 2D Mip filter~\cite{mip_gs}, thereby providing a more accurate approximation of the 2D box filter. AA-2DGS~\cite{younes2025anti} builds upon the ideas of Mip-Splatting~\cite{mip_gs} and incorporates them into 2DGS~\cite{huang20242d}. Based on spectral analysis, Spectral-GS~\cite{huang2025spectral} proposes 3D shape-aware splitting and 2D view-consistent filtering, effectively eliminating needle-like artifacts and preserving high-frequency details. Unfortunately, being limited by the inputs' resolution, these methods often suffer from over-blurriness when zooming in. 

Other methods address popping artifacts by improving sorting or volumetric rendering~\cite{radl2024stopthepop, mai2025ever, talegaonkar2025volumetrically}. Projection strategies have also been developed to reduce projection errors~\cite{huang2024error, wu20253dgut}. AAA-Gaussians~\cite{steiner2025aaa} aims to tackle these artifacts simultaneously. These approaches modify sorting, projection, or alpha-blending within the rendering pipeline. Other improvements focus on density control during reconstruction~\cite{huang2025spectral, kheradmand20243d, zhang2024pixel}. These improvements are tightly coupled with specific reconstruction/rendering procedures and largely overlook screen-space post-processing techniques, which are commonly employed in traditional real-time rendering. Furthermore, even the 2D filtering operations~\cite{mip_gs, liang2024analytic, huang2025spectral} are applied to projected Gaussians rather than directly to pixels. 
In contrast, our screen-space method addresses artifacts in a unified framework, while fully leveraging priors to enhance details. 

\noindent\textbf{Detail enhancement for 3D Gaussian splatting.} When trained on limited-resolution inputs, existing methods lack access to high-frequency information, leading to needle-like artifacts~\cite{kerbl20233d} or over-blurred results~\cite{mip_gs, liang2024analytic}. Inspired by advances in super-resolution, GaussianSR~\cite{yu2024gaussiansr}, SuperGaussian~\cite{shen2024supergaussian}, and SRGS~\cite{feng2024srgs} leverage StableSR~\cite{wang2024stablesr} to enhance fine-grained details. GaussianSR~\cite{hu2025gaussiansr} focuses on arbitrary-scale super-resolution (ASSR) of 2D images, rather than super-resolution of 3D scenes. Since StableSR~\cite{wang2024stablesr} is designed for single-image super-resolution, applying uniform enhancement across the entire image, rather than focusing on specific regions, can compromise multi-view consistency. To this end, SplatSuRe~\cite{asthana2025splatsure} introduces a per-Gaussian fidelity score and a selective super-resolution training framework. It jointly optimizes 3DGS~\cite{kerbl20233d} with low-resolution (LR) and super-resolution (SR) supervision, adding generative details only where necessary. These training-time methods are fundamentally orthogonal to our approach, which applies rendering-oriented post-processing at test time. We further use an entropy map to locate salient artifact regions and predict the residual. Qualitative examples in the supplementary material suggest visually coherent results across the tested views, although our method does not explicitly enforce cross-view consistency.

Moreover, for a given view direction, 3DGS assigns each primitive a constant color, limiting its ability to represent high-frequency details. SuperGS~\cite{xu2024supergaussians}, GSTex~\cite{rong2025gstex}, NeST-Splatting~\cite{zhang2025nest}, and Textured-GS~\cite{chao2025textured} propose Gaussian primitives with spatially varying textures, effectively preserving fine-grained details. However, NeST-Splatting~\cite{zhang2025nest} suffers from slower training and rendering due to the overhead of multi-resolution feature querying and MLP decoding. In contrast, our lightweight neural filtering incurs minimal additional runtime cost.

\noindent\textbf{Post-processing for real-time rendering.}
Deep learning-based denoising and reconstruction have witnessed significant advancements in the context of Monte Carlo (MC) rendering over the past decade~\cite{bako2017kernel, back2022self, vogels2018denoising}. While traditional analytical filters~\cite{dammertz2010edge, schied2017spatiotemporal} remain the staple for low-latency applications, neural denoisers have set new benchmarks in visual fidelity by effectively mitigating complex noise distributions. Early architectures primarily relied on Kernel Prediction Networks (KPN) to preserve high-frequency details~\cite{bako2017kernel}, though often at the expense of memory bandwidth. To address these efficiency constraints, recent research has gravitated toward lightweight frameworks~\cite{meng2020real} and joint denoising-upscaling paradigms~\cite{back2022self}. These methods capitalize on the performance gains of low-resolution rendering while employing a unified network to share latent feature representations for concurrent artifact suppression and resolution enhancement. Furthermore, the integration of auxiliary buffers (e.g., G-buffers) via feature modulation~\cite{xu2019adversarial} has proven crucial for guiding the reconstruction process. Inspired by neural post-processing schemes in MC rendering, our method incorporates a neural post-processing module into the 3DGS rendering pipeline to eliminate various artifacts generated during the rendering process.

\section{Problem formulation}
\label{sec:problem_formulation}



\begin{figure*}[t]
    \centering
    \includegraphics[page=1, width=1\textwidth]{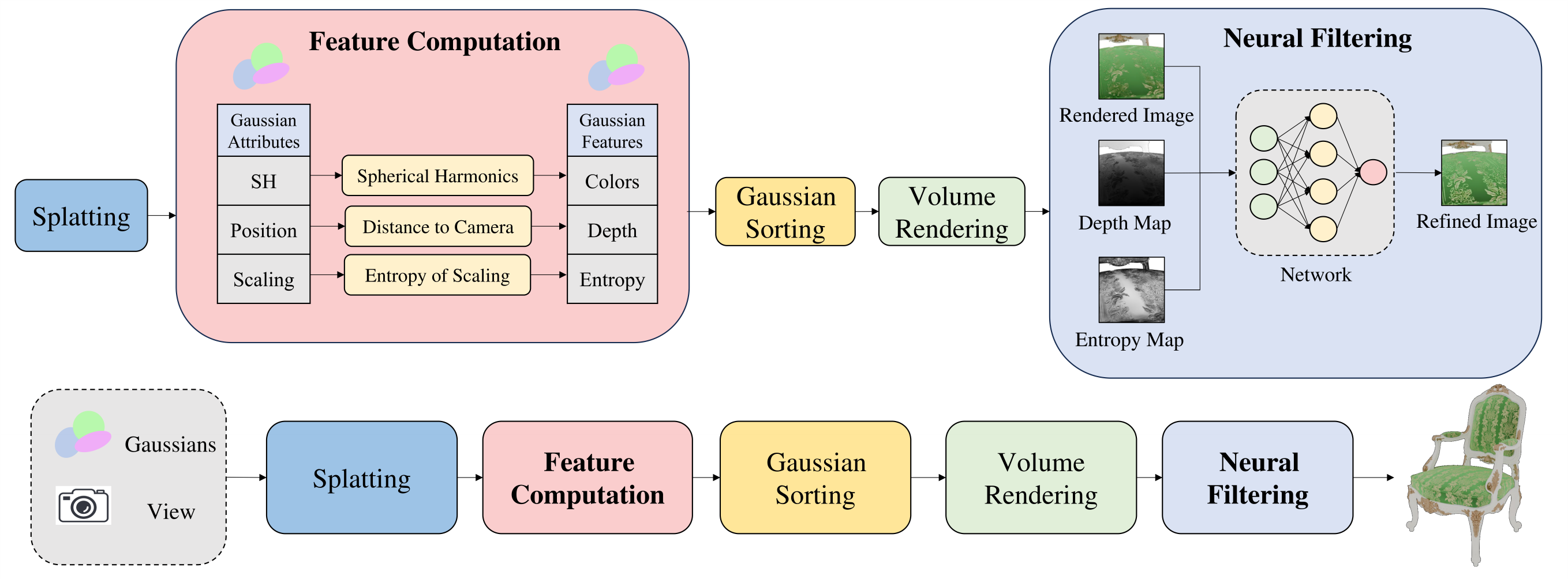}
    \caption{Overview of GS-Filter integrated into a standard 3DGS rendering pipeline. The bottom row shows the complete workflow, while the top row details feature computation and neural filtering. Spherical-harmonic coefficients, Gaussian positions, and scaling factors are converted into colors, depths, and scale-entropy values, respectively. After Gaussian sorting and volume rendering, the rendered image, depth map, and entropy map are jointly fed to a lightweight network to generate the refined image. GS-Filter therefore operates as a screen-space post-processing module while preserving the underlying Gaussian representation and extending rasterization to output auxiliary feature maps.}
    \label{fig:integration}
\end{figure*}

\noindent\textbf{3D Gaussian splatting.} 3DGS represents scenes using a set of anisotropic 3D Gaussians, rendered via a differentiable rasterization pipeline. Each primitive is defined by its position $\mathbf{p}_k$ and covariance $\Sigma = RSS^\top R^\top$, where $R$ and $S$ denote rotation and scaling:
\begin{equation}
\mathcal{G}(\mathbf{p}) = \exp \left( -\frac{1}{2} (\mathbf{p} - \mathbf{p}_k)^\top \Sigma^{-1} (\mathbf{p} - \mathbf{p}_k) \right)
\end{equation}
Let $W$ denote the $3\times3$ rotation component of the world-to-camera transformation and $J$ the $2\times3$ Jacobian of the projection onto the image plane. The projected 2D Gaussian $\mathcal{G}^{\text{2D}}$ has covariance $\Sigma^{\text{2D}} = JW\Sigma W^\top J^\top$ and center $\boldsymbol{\mu}_k$, the projection of $\mathbf{p}_k$~\cite{zwicker2002ewa}. The final color $\mathbf{c}(\mathbf{x})$ is computed via front-to-back volumetric alpha blending:
\begin{equation}
\mathbf{c}(\mathbf{x}) = \sum_{k=1}^{K} \mathbf{c}_k \alpha_k \mathcal{G}_k^{2D}(\mathbf{x}) \prod_{j=1}^{k-1} (1 - \alpha_j \mathcal{G}_j^{2D}(\mathbf{x}))
\end{equation}
where $\alpha_k$ and $c_k$ are the opacity and view-dependent color of the $k$-th Gaussian, optimized using a photometric loss. To prevent projected Gaussians from becoming sub-pixel, we apply a screen-space dilation $s\mathbf{I}$:
\begin{equation}
G^{2D}_k(\mathbf{x}) = \exp \left( -\frac{1}{2} (\mathbf{x}-\boldsymbol{\mu}_k)^{\mathrm T} (\boldsymbol{\Sigma}^{2D}_k + s\mathbf I)^{-1} (\mathbf{x}-\boldsymbol{\mu}_k) \right)
\end{equation}
where $s$ is a scalar hyperparameter. This operation mimics mathematical morphology by expanding the Gaussian's scale while preserving its peak intensity.

\noindent\textbf{Neural filtering for 3D Gaussian splatting.}
3DGS employs a differentiable rendering framework and jointly optimizes all Gaussian parameters, including position, scale, and appearance, by backpropagating a multi-view photometric loss, which significantly enhances its representation capability and reconstruction quality. However, this optimization process, which relies on screen-space dilation, suffers from an inherent scale ambiguity: Due to the use of a fixed-size screen-space Gaussian kernel, 3D Gaussians with different scales may produce similar projections, resulting in insufficient constraints on the scale parameters. In practice, this implicit shrinkage bias causes 3DGS to systematically underestimate the scales of Gaussians. While this issue is less noticeable at similar sampling rates, it leads to erosion effects and high-frequency artifacts when zooming in, making Gaussian structures appear unrealistically thin. Our goal is to eliminate the artifacts caused by these elongated Gaussians during rendering as much as possible, while avoiding the introduction of significant additional computational overhead.

Mathematically, we formulate the problem as follows: Given a trained Gaussian scene and a camera viewpoint, together with the corresponding rendered image $I_{\text{render}}$, our method aims to recover fine-scale details so as to minimize the difference between the refined image $I_{\text{refined}}$ and the ground-truth image $I_{\text{target}}$, as described in Eq. \ref{eq:optimization_target}, where $\theta$ denotes the parameters of our method.

\begin{equation}
    \min_{\theta} \| I_{\text{refined}} - I_{\text{target}} \|.
\label{eq:optimization_target}
\end{equation}

To achieve this goal, we introduce a post-process screen-space filter based on a lightweight neural network into the 3DGS rendering pipeline, which further refines the images originally produced by 3DGS. This stage takes the rendered image $I_{\text{render}}$ along with several feature maps that can be easily obtained during the rendering process as input, and recovers the missing fine-scale details through the neural network, producing the refined output image $I_{\text{refined}}$.

Unlike existing methods that add additional filtering steps during projection or introduce constraints during training like Mip-Splatting~\cite{mip_gs}, our approach does not require any modifications to the 3DGS projection or training process. As a result, our module can be easily integrated into any existing 3DGS pipeline and recover details that are lost during training at the final rendering stage. For the original 3DGS pipeline, our method eliminates artifacts caused by overly elongated Gaussians. For Mip-Splatting and other methods that cause over-blur, our method is capable of reconstructing some fine details. This further validates the general applicability of our method. The integration of our method into the 3DGS rendering pipeline is illustrated in Fig.~\ref{fig:integration}.

In summary, our neural filtering module of 3DGS offers the following key advantages:
\begin{itemize}
    \item {\bfseries Plug-and-play:} 
    Our method offers a purely inference-time solution, eliminating the need for retraining or fine-tuning the 3DGS scene.
    \item {\bfseries Non-intrusive integration:} 
    Our neural filter operates after rendering, using RGB, depth, and entropy maps. Integration requires auxiliary feature outputs from the rasterizer but does not alter the trained Gaussian representation.
    \item {\bfseries Lightweight \& scene-independent:} 
    For a fixed network, hardware configuration, and numerical precision, neural filtering latency depends primarily on the output resolution and remains approximately constant across scenes at a fixed resolution. The additional cost of generating depth and entropy maps during rasterization can also depend on scene complexity.

\end{itemize}

\section{Method}
\label{sec:method}


\begin{figure*}[t]
    \centering
    \includegraphics[page=1, width=1\textwidth]{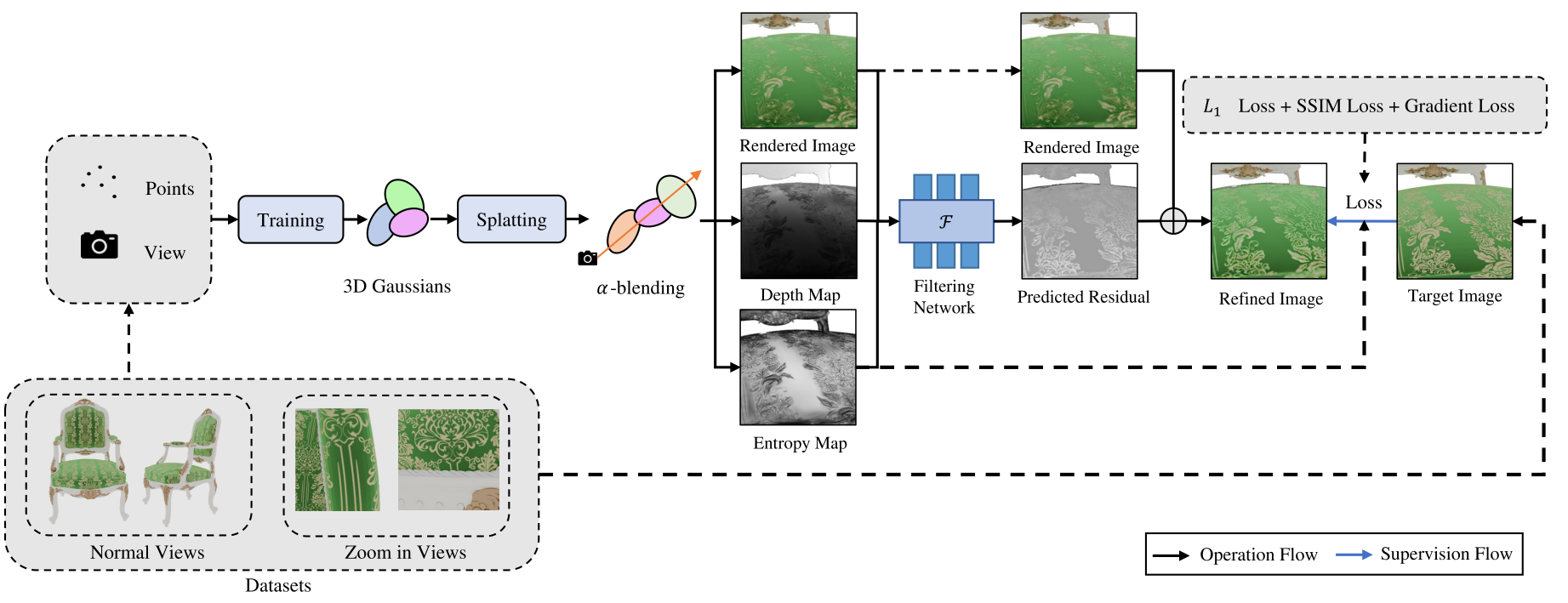}
    \caption{Overview of our framework. When rendering a 3DGS scene, we extract the rendered image, depth map, and entropy map as inputs to our filtering network. The network learns to predict a residual that captures artifacts and missing details. The final refined image is generated by adding this residual back to the initial rendered image.}
    \label{fig:method_pipeline}
\end{figure*}

\subsection{Overview}
\label{subsection:overview}
Given a 3DGS scene, our goal is to eliminate rendering artifacts caused by needle-like Gaussians formed during the 3DGS training process---particularly when the camera's  FOV is narrowed or the viewpoint is zoomed in. We aim to recover geometric and textural details to enhance rendering quality while minimizing additional computational overhead. 

To this end, we train a lightweight neural network (Sec.~\ref{subsection:networkDesign}) that takes the RGB images, depth maps, and entropy maps rendered by 3DGS as input and predicts the residual between the input and target images. This residual is then added to the input image to obtain the refined result  $I_{\text{refined}}$ (Sec.~\ref{subsection:networkDesign}). By designing specific loss functions, the network learns to recover information lost during the 3DGS training process (Sec.~\ref{subsection:loss}). Finally, we construct a dedicated dataset for network training, ensuring that the model effectively eliminates artifacts while maintaining high-fidelity rendering performance at typical observation distances (Sec.~\ref{subsection:dataset}).

\subsection{Auxiliary feature maps}
\label{subsection:auxiliary_feature_maps}
The original 3DGS pipeline obtains the final rendering result for each ray through alpha blending. In addition to blending the view-dependent colors evaluated from the Gaussians' spherical-harmonic coefficients to derive the final color, we incorporate two additional feature maps to facilitate network learning.

\noindent\textbf{Depth map.} Since needle-like artifacts primarily occur when the camera is close to the rendered objects, we introduce depth maps as input features to assist the network in learning the relationship between depth and artifacts. Although several studies have explored depth map extraction for 3DGS scenes, our objective is to minimize modifications to the original pipeline. Therefore, we generate a single-channel depth map by accumulating the distance from each Gaussian to the camera along each ray. Finally, we apply a non-linear transform to the depth values, mapping them into a more uniform feature space to better adapt to the network's learning process:

\begin{equation}
    I'_{depth} = \log \left( \frac{1}{I_{depth}} + 1 \right)
\end{equation}

\noindent\textbf{Entropy map.} In addition to the depth map, we generate an entropy map representing the anisotropy of the Gaussians to identify regions in the image more prone to needle-like artifacts. Specifically, we perform the following decomposition of the 3DGS covariance matrix:
\begin{equation}
\Sigma = \mathbf{R S S}^{\top} \mathbf{R}^{\top} = \mathbf{R} \left( \mathbf{S S}^{\top} \right) \mathbf{R}^{-1} = \mathbf{R} \mathrm{diag} \left( s_1^2, s_2^2, s_3^2 \right) \mathbf{R}^{-1}
\end{equation}
where the rotation matrix $\mathbf{R}$ is an orthogonal matrix (satisfying $\mathbf{R}^{\top} = \mathbf{R}^{-1}$), $s_1, s_2, s_3$ are the standard deviations along the Gaussian's three principal axes ~\cite{kerbl20233d}, and $s_1^2, s_2^2, s_3^2$ are the eigenvalues (spectrum) of the covariance matrix $\Sigma$. 
The spectral entropy of a Gaussian distribution~\cite{shannon1948mathematical, von2018mathematical, wei2024large} is defined as:
{\small
\begin{equation}
\mathrm{H} (\Sigma) = -\sum_{i=1}^{3} \frac{s_i^2}{\mathrm{tr} (\Sigma)} \ln \frac{s_i^2}{\mathrm{tr} (\Sigma)},
\end{equation}
}
where $\mathrm{tr} (\Sigma) = s_1^2 + s_2^2 + s_3^2$. This metric serves as a measure for the shape or degree of anisotropy of the Gaussian distribution.

It can be readily proven that the spectral entropy attains its maximum when $s_1 = s_2 = s_3$, as shown in Fig.~\ref{fig:entropy_map}. Conversely, if any single scale $s_i$ significantly outweighs the others, the condition number increases while the spectral entropy decreases. Consequently, we employ the spectral entropy map as an input feature to guide the network in localizing needle-like Gaussians within the input images.

\begin{figure}[!t]
    \centering
    \includegraphics[page=1, width=\linewidth]{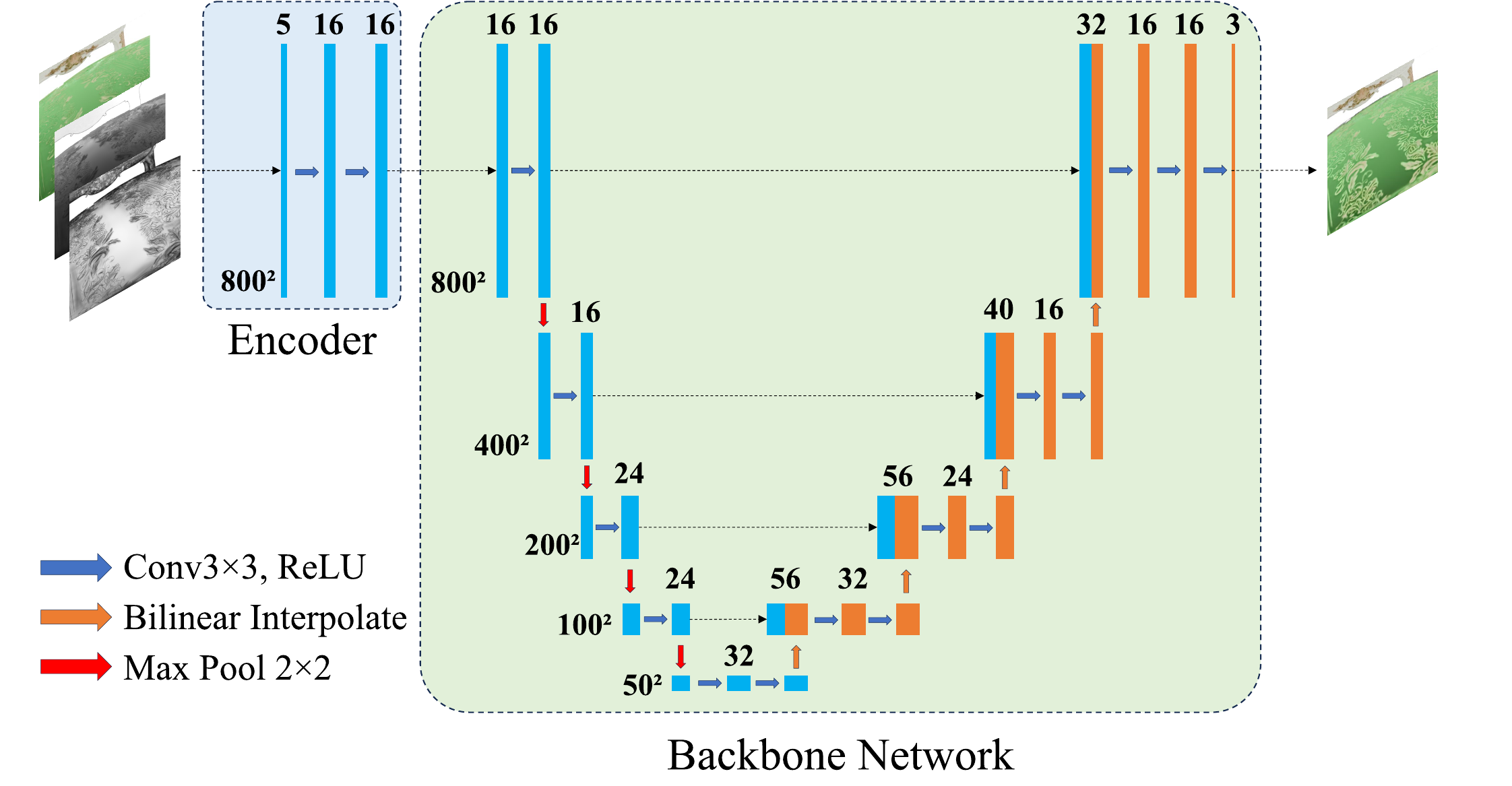}
    \caption{Network architecture for an $800\times800$ input. RGB, depth, and entropy features are fused and processed by a compact U-Net to predict an RGB residual. Labels indicate channel counts and spatial resolutions.}
    \label{fig:network}
\end{figure}
\setcounter{figure}{4}

\setcounter{figure}{6}
\begin{figure*}[!b]
  \centering
  \begin{minipage}{1.0\textwidth}
    \centering
    \includegraphics[width=1.0\textwidth,height=0.3\textheight,keepaspectratio]{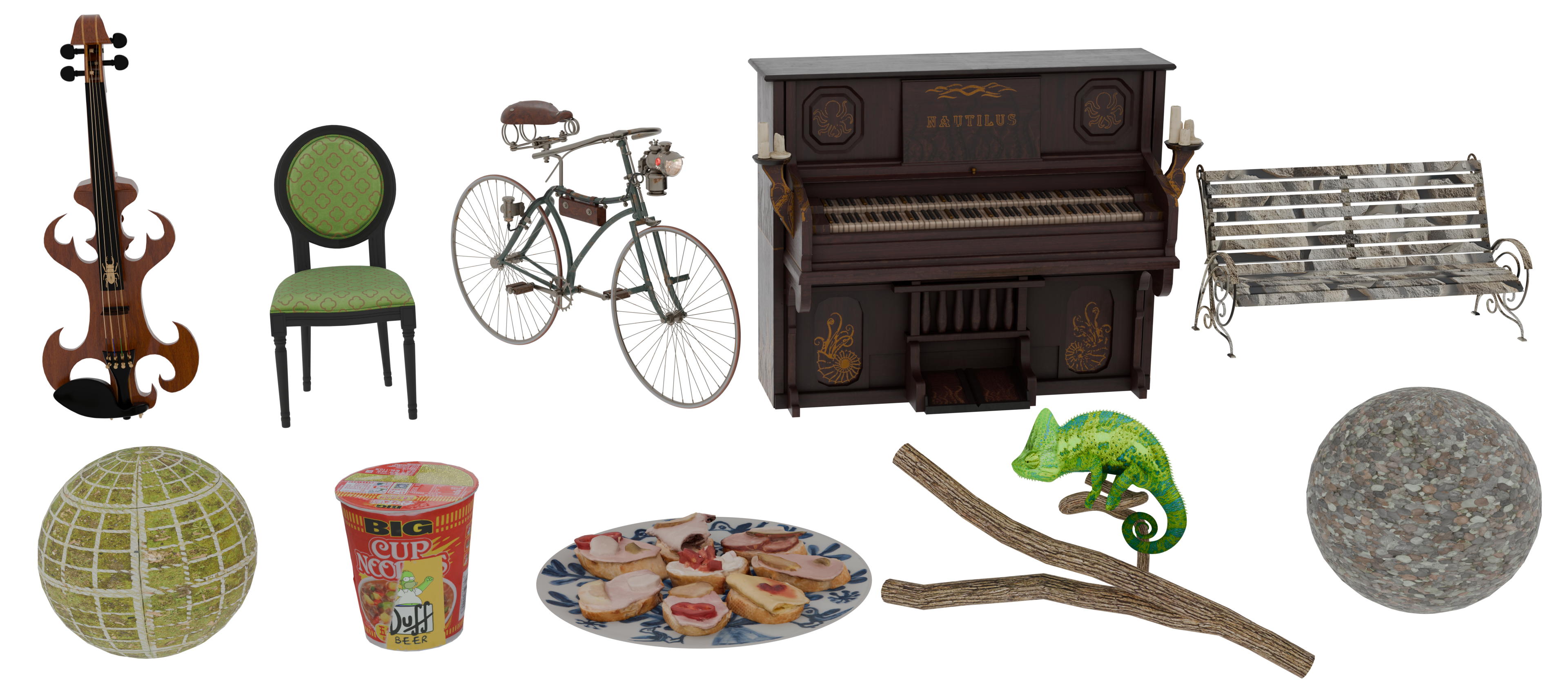}
    \caption{A selection of meshes used in our training pipeline. The inclusion of diverse geometric structures and rich textures ensures a comprehensive benchmark that effectively challenges and enhances the model's ability to generalize across varied cases.}
    \label{fig:datasets}
  \end{minipage}
\end{figure*}
\setcounter{figure}{4}

\setcounter{topnumber}{1}
\begin{figure}[!t]
    \centering
    \includegraphics[page=1, width=\linewidth]{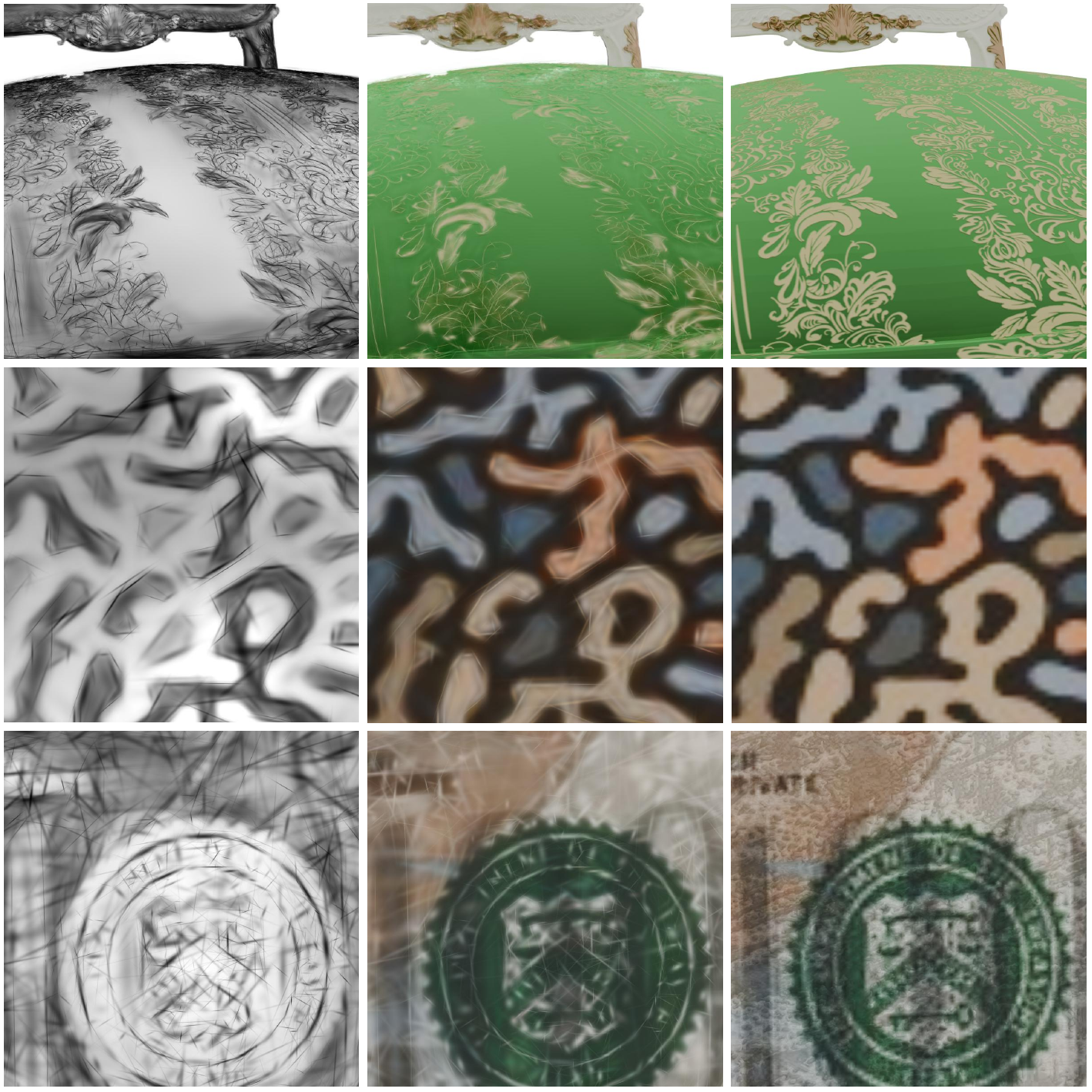}
    \begin{minipage}{0.8\linewidth}
        (a) entropy map \hfill (b) rendered image \hfill (c) target image
    \end{minipage}
    \caption{Visualization of the entropy map and a comparison between the 3DGS rendered image and the target image. It is evident that pixels with lower values in the entropy map correspond to the needle-like artifacts in the 3DGS rendered image, which represent regions where reconstruction is insufficient compared to the target image.}
    \label{fig:entropy_map_compare}
\end{figure}

\begin{figure}[t]
    \centering
    \includegraphics[page=1, width=\linewidth]{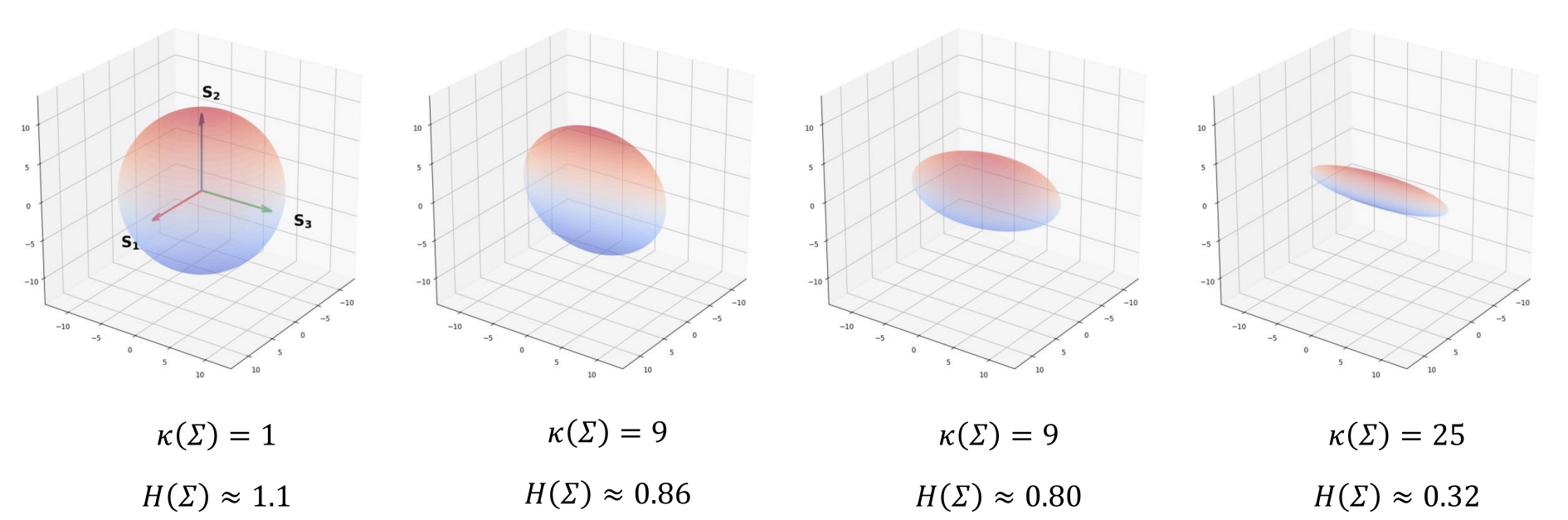}
    \caption{\textbf{Morphological variations of 3D Gaussians under a constant spectral radius.} The Gaussian spectrum consists of the eigenvalues $s_1^2, s_2^2, s_3^2$, where $s_i$ are the principal scales. Moving from left to right, a clear transition from isotropic to highly anisotropic shapes is observed, characterized by a monotonic decrease in spectral entropy and a corresponding rise in the condition number.}
    \label{fig:entropy_map}
\end{figure}
\setcounter{figure}{7}

\subsection{Network design}
\label{subsection:networkDesign}
To efficiently eliminate needle-like artifacts, we propose a lightweight residual learning framework. Instead of pixel synthesis from scratch, our network predicts the discrepancy $I_{\text{residual}} = I_{\text{target}} - I_{\text{render}}$, focusing on geometric and textural deficiencies where 3DGS reconstruction is insufficient. This strategy enables the recovery of fine-grained details often lost under conventional constraints.

The backbone is a compact U-Net, inspired by~\cite{afra2019open} and designed with reduced channel counts to limit inference cost, as illustrated in Fig.~\ref{fig:network}. A mini-encoder precedes the backbone to fuse and align features from the rendered image $I_{\text{render}}$, transformed depth map $I'_{\text{depth}}$, and auxiliary entropy map $I_{\text{entropy}}$. The refinement process is formulated as:
\begin{equation}
I_{\text{refined}} = I_{\text{render}} + F_{\text{U-Net}}(\text{Encoder}(I_{\text{render}}, I'_{\text{depth}}, I_{\text{entropy}}))
\end{equation}
where $F_{\text{U-Net}}$ denotes the compact backbone. The network predicts a correction to the rendered image, focusing its output on artifacts and missing details.

\subsection{Loss functions}
\label{subsection:loss}

The training objective is to minimize the discrepancy between the refined image $I_{\text{refined}}$ and the ground truth $I_{\text{target}}$. For each pixel $\mathbf{x}$, we define a composite loss map before spatial reduction:
\begin{equation}
\ell_{\text{base}}(\mathbf{x}) = \lambda_0 \ell_1(\mathbf{x}) + \lambda_1 \ell_{\text{SSIM}}(\mathbf{x}) + \lambda_2 \ell_{\text{grad}}(\mathbf{x}),
\end{equation}
where $\lambda_i$ are balancing weights and the three terms denote the local contributions of the $L_1$, SSIM, and gradient losses, respectively. The $L_1$ and SSIM terms supervise color and structural fidelity, while the gradient term addresses local image transitions associated with needle-like artifacts.

Furthermore, to concentrate the network's learning capacity on artifact-prone regions, we introduce a spatial weighting mechanism derived from spectral analysis. Observing that needle-like Gaussians typically correspond to low-entropy areas in the entropy map $I_{\text{entropy}}$, we generate a spatial weight map $W$ to prioritize these regions. Let $\widetilde{I}_{\text{entropy}}$ denote the entropy map normalized to $[0,1]$. We invert this normalized map and apply a max-pooling operation with radius $r$ to expand the influence of candidate artifact regions:
\begin{equation}
W = \text{MaxPool}(\mathbf{1} - \widetilde{I}_{\text{entropy}}, r).
\end{equation}
The final scalar objective aggregates the weighted local losses over the image domain $\Omega$:
\begin{equation}
\min_{\theta} L_{\text{total}} = \sum_{\mathbf{x}\in\Omega} W(\mathbf{x})\,\ell_{\text{base}}(\mathbf{x};\theta),
\end{equation}
where $\theta$ represents the learnable network parameters. This spatial loss-weighting strategy emphasizes artifact-prone regions. The ablation results in Sec.~\ref{subsection:ablation_study} show modest improvements in PSNR and SSIM when this weighting is included.

\setcounter{topnumber}{2}
\begin{figure*}[!tp]
    \centering
    \includegraphics[page=2, width=0.98\textwidth,height=0.87\textheight,keepaspectratio]{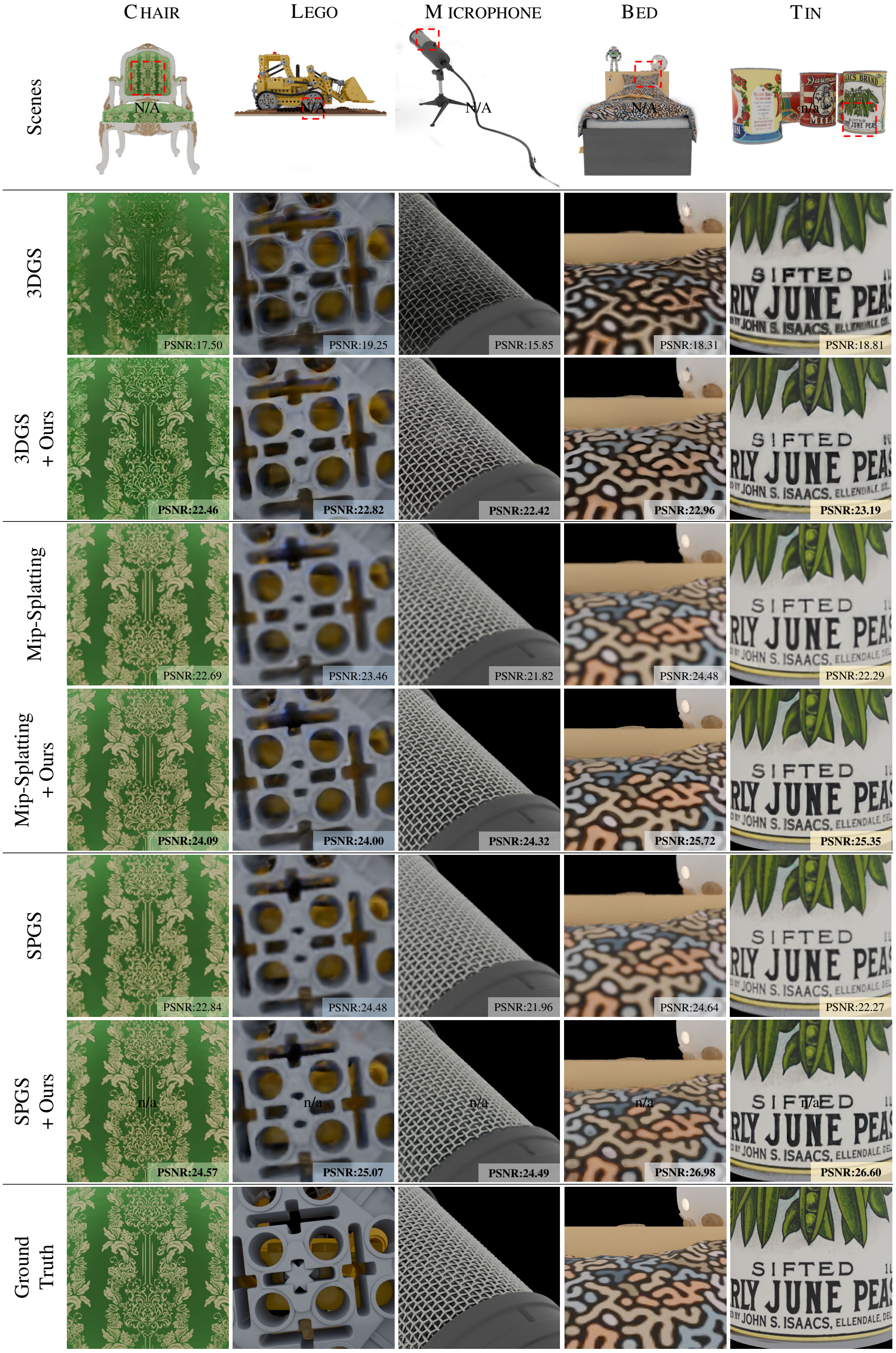}
    \caption{\textbf{Close-up comparisons on unseen synthetic scenes.} Columns show Chair, Lego, Microphone, Bed, and Tin; red boxes in the ``Scenes'' row mark the regions shown below. Each pair of rows compares a baseline (3DGS, Mip-Splatting, or SPGS) with its GS-Filter-enhanced result (``+ Ours''), followed by ground-truth references in the bottom row. Inset values report PSNR (dB; higher is better), with bold values indicating the better result within each pair. GS-Filter suppresses needle-like artifacts in 3DGS and recovers fine structures and high-frequency textures that are over-smoothed by Mip-Splatting and SPGS, as illustrated by the microphone grille, fabric patterns, and printed lettering. In Microphone and Tin, 3DGS + Ours also exceeds both unfiltered Mip-Splatting and SPGS in PSNR.}
    \label{fig:experiments1}
\end{figure*}

\newlength{\comparisonMetricWidth}
\begin{table*}[t]
\begin{minipage}{\textwidth}
  \centering
  \caption{Quantitative evaluation results across eight scenes. Each case reports PSNR, SSIM, and LPIPS. We test GS-Filter on 3DGS~\cite{kerbl20233d}, Mip-Splatting~\cite{mip_gs}, and SPGS~\cite{huang2025spectral}. The number of evaluation images varies across scenes; the average for each metric is computed over all evaluation images, with equal weight assigned to each image. Bold numbers indicate the best performance in each group.}
  \label{tab:comparison_comprehensive}
  \fontsize{7.5pt}{9pt}\selectfont
  \setlength{\tabcolsep}{2.5pt}
  \renewcommand{\arraystretch}{0.92}
  \setlength{\comparisonMetricWidth}{\dimexpr(\textwidth-55pt-30\tabcolsep-5\arrayrulewidth)/15\relax}
  \newcolumntype{G}{>{\centering\arraybackslash}p{\comparisonMetricWidth}}
  \raggedright

  \begin{tabular}{@{}>{\raggedright\arraybackslash}p{55pt}|GGG|GGG|GGG|GGG|GGG@{}}
    \toprule
    & \multicolumn{3}{c|}{chair}
    & \multicolumn{3}{c|}{drum}
    & \multicolumn{3}{c|}{ficus}
    & \multicolumn{3}{c|}{hotdog}
    & \multicolumn{3}{c}{lego}\\
    Method
    & PSNR$\uparrow$ & SSIM$\uparrow$ & LPIPS$\downarrow$
    & PSNR$\uparrow$ & SSIM$\uparrow$ & LPIPS$\downarrow$
    & PSNR$\uparrow$ & SSIM$\uparrow$ & LPIPS$\downarrow$
    & PSNR$\uparrow$ & SSIM$\uparrow$ & LPIPS$\downarrow$
    & PSNR$\uparrow$ & SSIM$\uparrow$ & LPIPS$\downarrow$\\
    \midrule
    \textit{3DGS}~\cite{kerbl20233d}
    & 22.00 & 0.779 & 0.179
    & 19.51 & 0.736 & \textbf{0.265}
    & 19.93 & 0.686 & 0.303
    & 32.89 & 0.918 & \textbf{0.201}
    & 24.66 & 0.757 & \textbf{0.247}\\
    \textit{3DGS+Ours}
    & \textbf{25.36} & \textbf{0.829} & \textbf{0.157}
    & \textbf{20.97} & \textbf{0.772} & 0.271
    & \textbf{21.93} & \textbf{0.744} & \textbf{0.218}
    & \textbf{35.05} & \textbf{0.924} & 0.212
    & \textbf{26.00} & \textbf{0.781} & 0.262\\
    \hdashline[0.5pt/1.5pt]
    \textit{Mip.}~\cite{mip_gs}
    & 25.82 & 0.828 & 0.255
    & 21.99 & 0.799 & 0.349
    & 23.30 & 0.747 & 0.385
    & 36.04 & 0.932 & 0.214
    & 28.23 & 0.822 & 0.330\\
    \textit{Mip.+Ours}
    & \textbf{26.80} & \textbf{0.855} & \textbf{0.162}
    & \textbf{22.60} & \textbf{0.821} & \textbf{0.248}
    & \textbf{24.41} & \textbf{0.801} & \textbf{0.196}
    & \textbf{36.41} & \textbf{0.934} & \textbf{0.194}
    & \textbf{28.79} & \textbf{0.828} & \textbf{0.251}\\
    \hdashline[0.5pt/1.5pt]
    \textit{SPGS}~\cite{huang2025spectral}
    & 25.97 & 0.833 & 0.247
    & 22.08 & 0.803 & 0.328
    & 23.77 & 0.750 & 0.344
    & 35.78 & 0.929 & 0.179
    & 28.68 & 0.836 & 0.301\\
    \textit{SPGS+Ours}
    & \textbf{26.31} & \textbf{0.850} & \textbf{0.180}
    & \textbf{22.13} & \textbf{0.814} & \textbf{0.255}
    & \textbf{23.92} & \textbf{0.778} & \textbf{0.225}
    & \textbf{35.99} & \textbf{0.930} & \textbf{0.171}
    & \textbf{29.07} & \textbf{0.839} & \textbf{0.250}\\
    \bottomrule
  \end{tabular}\\[6pt]

  \makebox[\textwidth][c]{%
  \begin{tabular}{@{}>{\raggedright\arraybackslash}p{55pt}|GGG|GGG|GGG|GGG@{}}
    \toprule
    & \multicolumn{3}{c|}{microphone}
    & \multicolumn{3}{c|}{bed}
    & \multicolumn{3}{c|}{tin}
    & \multicolumn{3}{c}{average}\\
    Method
    & PSNR$\uparrow$ & SSIM$\uparrow$ & LPIPS$\downarrow$
    & PSNR$\uparrow$ & SSIM$\uparrow$ & LPIPS$\downarrow$
    & PSNR$\uparrow$ & SSIM$\uparrow$ & LPIPS$\downarrow$
    & PSNR$\uparrow$ & SSIM$\uparrow$ & LPIPS$\downarrow$\\
    \midrule
    \textit{3DGS}~\cite{kerbl20233d}
    & 19.13 & 0.757 & 0.167
    & 21.63 & 0.798 & 0.232
    & 23.32 & 0.811 & 0.219
    & 22.56 & 0.770 & 0.235\\
    \textit{3DGS+Ours}
    & \textbf{23.63} & \textbf{0.829} & \textbf{0.153}
    & \textbf{24.71} & \textbf{0.845} & \textbf{0.205}
    & \textbf{25.29} & \textbf{0.836} & \textbf{0.208}
    & \textbf{25.06} & \textbf{0.813} & \textbf{0.212}\\
    \hdashline[0.5pt/1.5pt]
    \textit{Mip.}~\cite{mip_gs}
    & 25.03 & 0.832 & 0.267
    & 25.64 & 0.851 & 0.277
    & 27.45 & 0.873 & 0.221
    & 26.32 & 0.826 & 0.298\\
    \textit{Mip.+Ours}
    & \textbf{26.09} & \textbf{0.856} & \textbf{0.171}
    & \textbf{26.83} & \textbf{0.866} & \textbf{0.222}
    & \textbf{28.59} & \textbf{0.887} & \textbf{0.161}
    & \textbf{27.21} & \textbf{0.850} & \textbf{0.202}\\
    \hdashline[0.5pt/1.5pt]
    \textit{SPGS}~\cite{huang2025spectral}
    & 25.28 & 0.841 & 0.249
    & 26.21 & 0.875 & 0.252
    & 28.12 & 0.900 & 0.181
    & 26.63 & 0.835 & 0.269\\
    \textit{SPGS+Ours}
    & \textbf{26.30} & \textbf{0.864} & \textbf{0.172}
    & \textbf{26.71} & \textbf{0.878} & \textbf{0.219}
    & \textbf{28.72} & \textbf{0.901} & \textbf{0.141}
    & \textbf{26.85} & \textbf{0.845} & \textbf{0.205}\\
    \bottomrule
  \end{tabular}%
  }
\end{minipage}
\end{table*}

\subsection{Datasets}
\label{subsection:dataset}

To train our model, we construct a dataset comprising over 100 synthetic scenes generated in Blender. Specifically, one portion of the dataset consists of synthetic view sequences rendered from various meshes to ensure geometric and textural diversity. Another portion utilizes the same meshes but incorporates high-resolution, high-frequency textures; under this configuration, the reconstructed 3DGS scenes exhibit prominent needle-like artifacts during camera zoom-ins, thereby providing more targeted training samples for the network. Examples of the meshes used are shown in Fig.~\ref{fig:datasets}.

We designed two categories of camera trajectories for data acquisition: 
\begin{enumerate}
\item \textbf{Orbital trajectories}, where the camera revolves around the object to capture surface features from diverse perspectives, ensuring the diversity of the dataset;
\item \textbf{Forward-moving trajectories} transition from distant to close-up views. This dual-trajectory strategy serves two purposes: first, forward-moving paths provide continuous depth variations, helping the network characterize depth's impact on reconstruction since artifacts intensify at close range. Second, by retaining original camera poses, we aim to reduce overfitting to close-ups and preserve image quality at viewpoints where needle-like artifacts are minimal.
\end{enumerate}

This sampling strategy exposes the network to both close-up views and the original training viewpoints, with the aim of improving artifact suppression across the sampled camera distances.

\section{Experiments}
\label{sec:experiments}

\subsection{Experimental settings}
\label{subsection:experiment settings}

To evaluate the effectiveness of our proposed method, we conduct extensive tests on the NeRF-Synthetic dataset~\cite{mildenhall2021nerf} and several custom-made scenes. Since our approach requires reference images from close-up perspectives, we leveraged the underlying meshes of the NeRF-Synthetic dataset and utilized Blender to re-render a comprehensive dataset containing both standard training views and zoom-in views. All test scenes are excluded from network training, allowing us to evaluate generalization to unseen scenes. The image quality metrics employed for evaluation include PSNR, SSIM, and LPIPS. All experiments are performed on a single NVIDIA RTX 4090 GPU with a consistent set of hyper-parameters. At $800\times800$ and $1920\times1080$ resolutions, neural filtering takes 1.507~ms and 2.949~ms per frame, respectively. Across the five runtime evaluation scenes, auxiliary feature generation adds an average of 0.042~ms and 0.145~ms, bringing the mean total overhead over the original 3DGS renderer to approximately 1.55~ms and 3.09~ms, respectively. Detailed runtime breakdowns are provided in Sec.~S2 of the supplementary material.

\begin{figure*}[!t]
    \centering
    \includegraphics[page=1, width=0.9\textwidth,height=0.62\textheight,keepaspectratio]{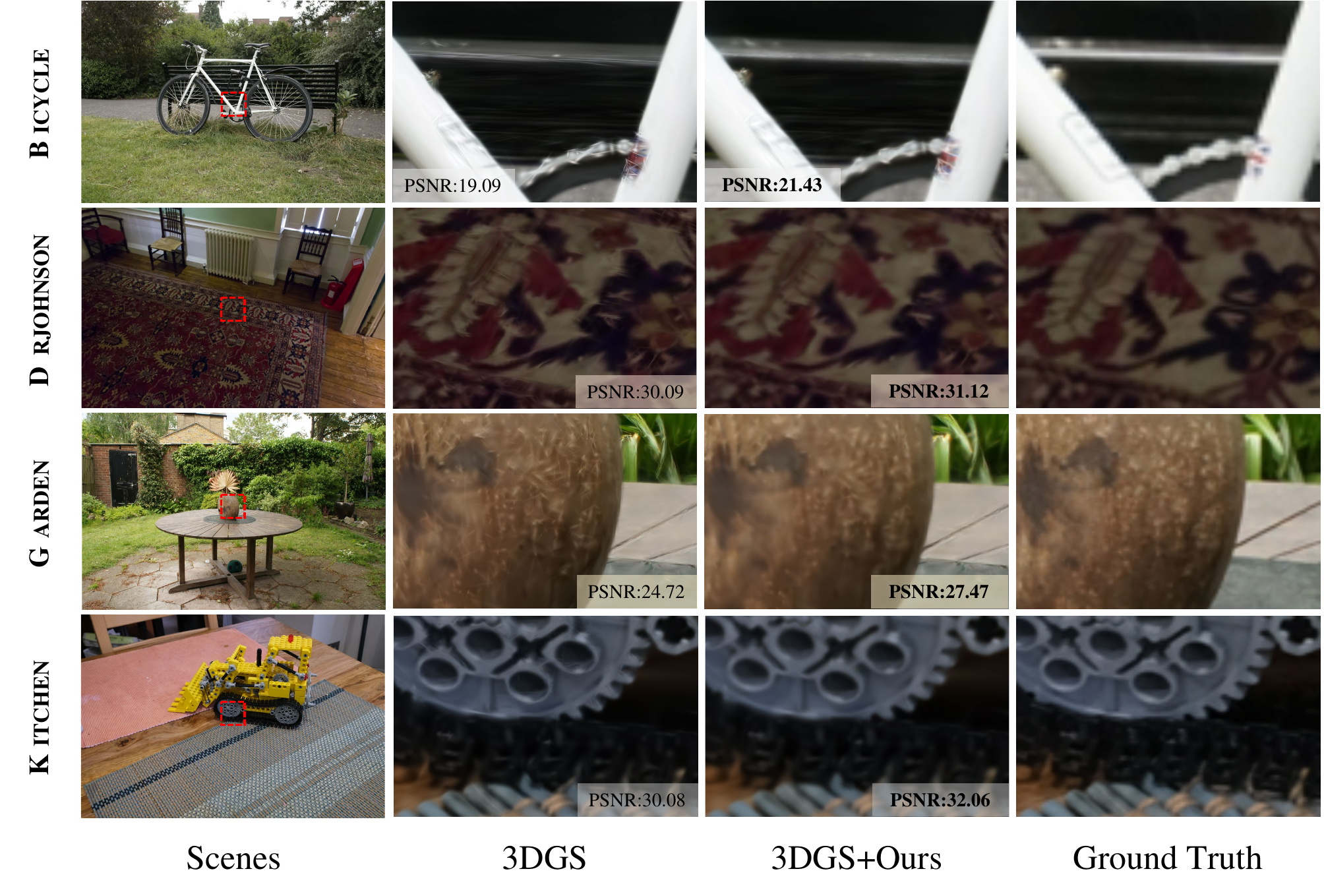}
    \caption{\textbf{Close-up comparisons on real-world scenes.} Rows show Bicycle, DrJohnson, Garden, and Kitchen. Red boxes in the first column mark the regions compared in the remaining columns: 3DGS, 3DGS refined by GS-Filter, and reference images. The column labeled ``Ground Truth'' contains upsampled dataset images used as approximate references because captured close-up ground truth is unavailable. Inset values report PSNR (dB), with bold values indicating the better result in each row. Despite being trained only on synthetic data, GS-Filter reduces needle-like artifacts and improves the clarity of structures and textures in these real-world examples.}
    \label{fig:experiments2}
    \vspace{6pt}
    \begin{minipage}{\textwidth}
  \centering
  \captionof{table}{\textbf{Quantitative evaluation on four real-world scenes with the FOV scaled to 5\% of the original camera's FOV.} The factor 0.05 is dimensionless. We compare 3DGS with GS-Filter-enhanced 3DGS on Bicycle, DrJohnson, Garden, and Kitchen, and report the mean across scenes. Metrics are computed against upsampled dataset images used as approximate references. Higher PSNR and SSIM and lower LPIPS indicate better quality; bold values mark the better result for each metric. GS-Filter improves all three metrics in every scene, increasing mean PSNR from 29.14 to 30.10 dB and reducing mean LPIPS from 0.138 to 0.090.}
  \label{tab:comparison_comprehensive_real}
  \scriptsize
  \setlength{\tabcolsep}{2.2pt}
  \renewcommand{\arraystretch}{0.92}

  \resizebox{\textwidth}{!}{%
  \begin{tabular}{@{}l|ccc|ccc|ccc|ccc|ccc@{}}
    \toprule
    & \multicolumn{3}{c|}{Bicycle (FOV $\times\,0.05$)}
    & \multicolumn{3}{c|}{DrJohnson (FOV $\times\,0.05$)}
    & \multicolumn{3}{c|}{Garden (FOV $\times\,0.05$)}
    & \multicolumn{3}{c|}{Kitchen (FOV $\times\,0.05$)}
    & \multicolumn{3}{c}{average}\\
    Method
    & PSNR$\uparrow$ & SSIM$\uparrow$ & LPIPS$\downarrow$
    & PSNR$\uparrow$ & SSIM$\uparrow$ & LPIPS$\downarrow$
    & PSNR$\uparrow$ & SSIM$\uparrow$ & LPIPS$\downarrow$
    & PSNR$\uparrow$ & SSIM$\uparrow$ & LPIPS$\downarrow$
    & PSNR$\uparrow$ & SSIM$\uparrow$ & LPIPS$\downarrow$\\
    \midrule
    \textit{3DGS}~\cite{kerbl20233d}
    & 25.33 & 0.887 & 0.241
    & 34.42 & 0.976 & 0.054
    & 28.55 & 0.962 & 0.164
    & 28.25 & 0.936 & 0.091
    & 29.14 & 0.940 & 0.138\\
    \textit{3DGS+Ours}
    & \textbf{26.97} & \textbf{0.918} & \textbf{0.151}
    & \textbf{34.73} & \textbf{0.979} & \textbf{0.044}
    & \textbf{29.93} & \textbf{0.977} & \textbf{0.088}
    & \textbf{28.78} & \textbf{0.942} & \textbf{0.076}
    & \textbf{30.10} & \textbf{0.954} & \textbf{0.090}\\
    \bottomrule
  \end{tabular}%
  }
\end{minipage}

\end{figure*}

\subsection{Evaluation}
\label{subsection:evaluation}
\subsubsection{Evaluation on synthetic datasets}
To evaluate the generalizability of GS-Filter, we integrate it as a plug-and-play post-processing module into various rendering pipelines, including 3DGS~\cite{kerbl20233d}, Mip-Splatting~\cite{mip_gs}, and SPGS~\cite{huang2025spectral}. Given the distinct artifact characteristics of each method, we train a separate filtering model for each pipeline. Thus, cross-pipeline applicability refers to the filtering framework; the experiments do not assume that a single set of trained weights transfers across pipelines. Quantitative and qualitative results, summarized in Table~\ref{tab:comparison_comprehensive} and Fig.~\ref{fig:experiments1}, show improved aggregate metrics for all three baselines. Some individual scene metrics, such as LPIPS for 3DGS on Drum, Hotdog, and Lego, do not improve.

The improvements are particularly evident in regions containing thin structures, high-frequency textures, and strong view-dependent changes. In addition to suppressing needle-like artifacts in the original 3DGS results, GS-Filter effectively recovers fine-scale details that are typically over-smoothed in Mip-Splatting and SPGS. Although our method is designed as a pipeline-agnostic enhancement, applying GS-Filter solely to the original 3DGS also outperforms specialized artifact-suppression methods in certain scenarios, as illustrated by the ``Microphone'' and ``Tin'' scenes in Fig.~\ref{fig:experiments1}. These results indicate that the proposed screen-space filter can improve reconstruction quality without retraining the underlying Gaussian scene.

\subsubsection{Evaluation on real-world datasets}
We further evaluate GS-Filter on real-world datasets~\cite{aanaes2016large, mildenhall2019local, barron2022mip}, including DrJohnson from Deep Blending~\cite{hedman2018deepblending}. These open-source datasets provide only a limited number of images captured from fixed distances and viewpoints, and therefore do not include ground-truth images of regions observed in close proximity to the scene surfaces. To obtain approximate evaluation references, we render the scenes under different fields of view and use upsampled versions of the available dataset images as reference images. For Table~\ref{tab:comparison_comprehensive_real}, we set $\mathrm{FOV}_{\mathrm{eval}} = 0.05\,\mathrm{FOV}_{\mathrm{original}}$, where $\mathrm{FOV}_{\mathrm{original}}$ is the original camera's field of view; 0.05 is a dimensionless scale factor.

This setup represents a practical compromise: collecting sufficient close-up real-world images, reconstructing the corresponding 3DGS scenes, and rendering regions containing prominent needle-like Gaussians would require substantial additional effort. We therefore adopt this protocol to assess the generalization capability of GS-Filter in real-world scenarios. Given this setting, we present only a comparison between our method and the original 3DGS.

Despite the approximate nature of these evaluation references, the results demonstrate that GS-Filter generalizes to real-world scenes to a meaningful extent. In particular, it effectively suppresses needle-like Gaussian artifacts as the camera’s field of view narrows, while recovering sharper structures and improving overall rendering quality and visual fidelity, as shown in Fig.~\ref{fig:experiments2}.

\begin{figure}[!t]
    \centering
    \includegraphics[page=1, width=\linewidth]{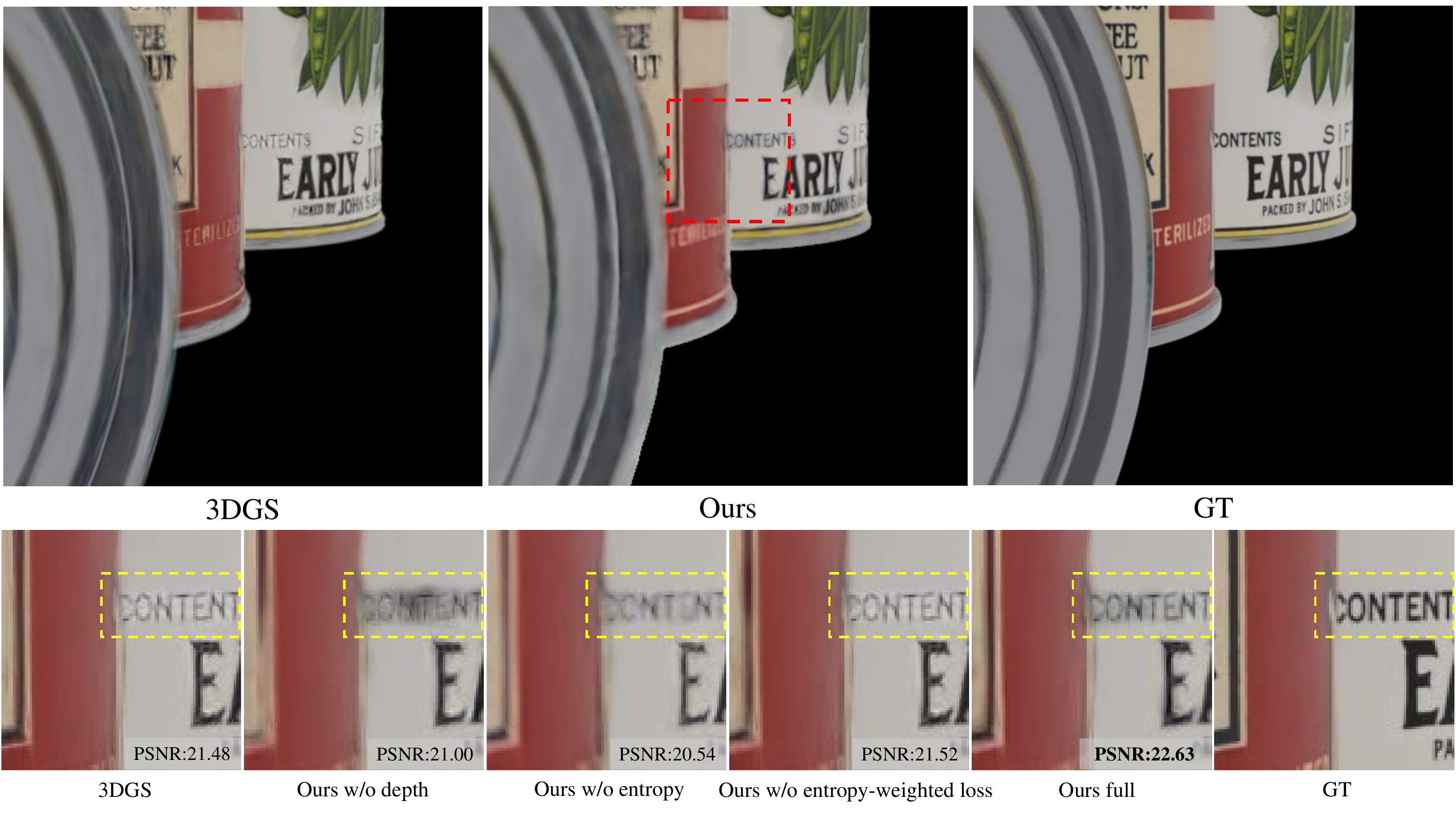}
    \caption{Qualitative ablation results. The full model is compared with variants that omit the depth input, the entropy input, or the entropy-weighted loss. The original 3DGS rendering and ground-truth image are included as references. PSNR values (dB) are computed over the displayed local region for each compared result.}
    \label{fig:ablation_image}

    \par\vspace{6pt}
\begin{minipage}{\linewidth}
  \centering
  \renewcommand{\arraystretch}{0.9} 
  \captionof{table}{Quantitative evaluation of the ablation study. Bold numbers indicate the best performance.}
  \label{tab:ablation_detailed}
  \begin{tabular}{l|ccc}
    \toprule
    Configuration & PSNR$\uparrow$ & SSIM$\uparrow$ & LPIPS$\downarrow$ \\
    \midrule
    w/o depth map as input                & 25.58 & 0.829 & \textbf{0.222} \\
    w/o entropy map as input              & 25.71 & 0.829 & 0.232 \\
    w/o entropy-weighted loss             & 25.75 & 0.826 & \textbf{0.222} \\
    \midrule
    \textbf{Ours (Full)}         & \textbf{25.89} & \textbf{0.830} & \textbf{0.222} \\
    \bottomrule
  \end{tabular}
\end{minipage}
\end{figure}

\subsection{Ablation study}
\label{subsection:ablation_study}
In this section, we conduct an ablation study to analyze the effectiveness of each key component in our method. We primarily evaluate performance variations in near-field scenarios, where the camera is in close proximity to the objects. As summarized in Table~\ref{tab:ablation_detailed}, we investigate the necessity of each module by omitting depth or entropy maps as inputs and disabling the entropy-weighted loss. The full model achieves the highest PSNR and SSIM among the tested configurations. LPIPS is unchanged at the reported precision when either the depth input or the entropy-weighted loss is removed. These results indicate that each component contributes to the measured reconstruction quality, although the magnitude of the improvement varies across metrics.

Qualitative comparisons in Fig.~\ref{fig:ablation_image} illustrate differences in recovered fine details between the full model and the ablated configurations.

\section{Limitations}
\label{sec:limitation}

\begin{figure}[h]
    \centering
    \includegraphics[page=1, width=\linewidth]{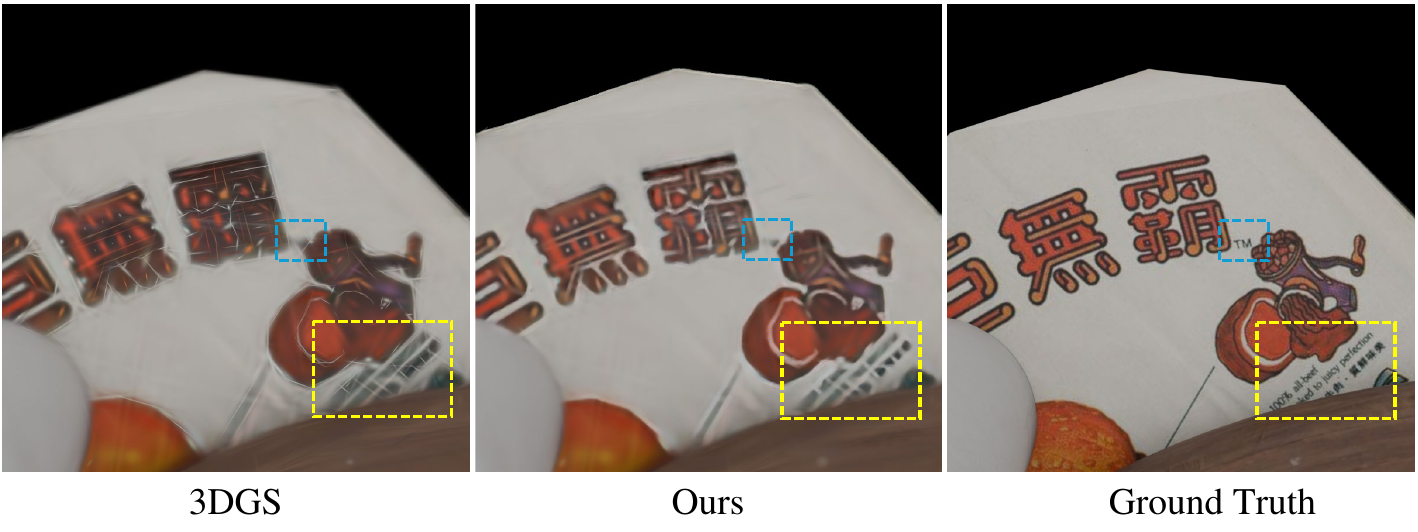}
    \caption{GS-Filter is unable to recover regions where the initial 3DGS reconstruction quality is so poor that the original details are completely unrecognizable, as indicated by the boxed areas in the figure.}
    \label{fig:limitations}
\end{figure}

While GS-Filter achieves promising results across various test scenes, it is still subject to certain limitations. First, our method relies entirely on screen-space rendering results, along with depth and entropy maps generated during the rendering process. This implies that GS-Filter's performance is highly dependent on the initial reconstruction and rendering quality of 3DGS. If the baseline reconstruction is of poor quality, our method has limited capacity to rectify such fundamental artifacts, as shown in Fig.~\ref{fig:limitations}.

Second, as a data-driven approach, our model relies on a vast amount of training data for supervised learning. Although we have utilized a dataset comprising over 100 reconstructed scenes for training, the performance remains suboptimal in certain edge cases. Therefore, achieving superior results would require a more complex and comprehensive dataset, encompassing images rendered at varying depths and a range of camera fields of view. Furthermore, as our method is currently trained exclusively on synthetic datasets, its performance on real-world scenes remains suboptimal. We believe this limitation can be addressed by incorporating a large-scale collection of reconstructed real-world scenes into the training process.

\section{Conclusion and future work}
\label{sec:conclusion}

We present GS-Filter, a lightweight screen-space neural filter that suppresses needle-like artifacts and restores fine details in 3DGS renderings. Depth and spectral entropy maps guide residual prediction, while entropy-weighted supervision emphasizes artifact-prone regions. Experiments demonstrate improvements across 3DGS, Mip-Splatting, and SPGS without retraining the underlying Gaussian scenes. On an RTX 4090 GPU, neural filtering takes approximately 1.5~ms at $800\times800$ and 2.9~ms at $1920\times1080$, supporting its use in real-time rendering pipelines.

Future work will focus on improving generalization to real-world scenes through more diverse training data and scene-specific fine-tuning. We also plan to explore explicit cross-view constraints to improve the consistency of recovered details under camera motion.

\bibliographystyle{eg-alpha-doi}
\bibliography{main}
\end{document}


\onecolumn
\maketitle

\begin{multicols}{2}
\section{View consistency}
\label{subsection:view_consistency}

GS-Filter operates in screen space and does not impose an explicit cross-view consistency constraint. Because its predictions depend on the current rendered image and auxiliary feature maps, changes in projected scale, perspective, and visibility provide a useful test of whether recovered details remain visually coherent. We examine this behavior qualitatively using the sampled views in Fig.~\ref{fig:experiments_view_consistency}.

The refined results preserve recognizable printed characters and texture patterns across scale changes. Under viewpoint changes, lettering and mechanical structures also retain a coherent appearance as their projections vary. These observations suggest that the detail recovery provided by GS-Filter is compatible with visual consistency across the illustrated views, even without a dedicated consistency loss.

\end{multicols}

\noindent
\begin{minipage}{\textwidth}
    \centering
    \includegraphics[page=1, width=0.82\textwidth]{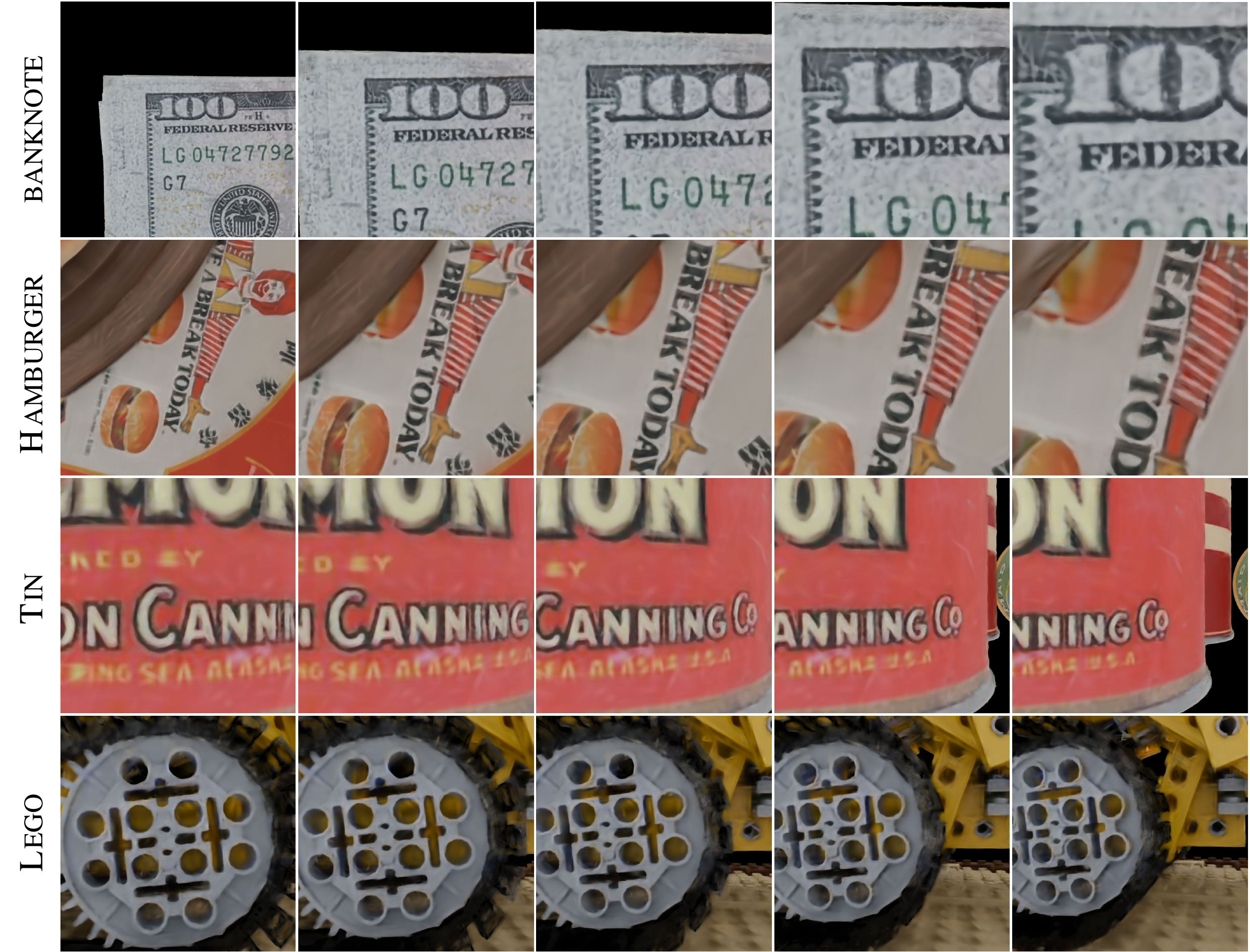}
    \captionof{figure}{\textbf{GS-Filter outputs under camera zooming and rotation.} From top to bottom, the rows show a banknote, food packaging, Tin, and Lego. Each row presents five sampled views of the same region. The first two rows vary the zoom level; the last two vary the viewing angle. The examples contain printed text, surface patterns, and fine mechanical structures for visual inspection across views.}
    \label{fig:experiments_view_consistency}
\end{minipage}

\clearpage

\begin{multicols}{2}
\section{Computational overhead}
\label{subsection:computational_overhead}

The additional computational overhead introduced by GS-Filter during the per-frame rendering process consists of two components:
(i) the extra cost of outputting depth and entropy maps during the 3DGS rasterization process, which scales with the number of Gaussians in the scene and the target rendering resolution;
(ii) the overhead from the neural network in the GS-Filter module, which, for a fixed network and hardware configuration, is independent of the Gaussian count and depends on the rendering resolution.

As shown in Fig.~\ref{fig:experiments_time_800p} and Fig.~\ref{fig:experiments_time_1080p}, the cost of outputting additional feature maps is small in the evaluated scenes. Consequently, the primary additional cost per frame is the network processing time. On an NVIDIA RTX 4090 GPU, this step incurs an overhead of approximately 1.5~ms at $800 \times 800$ resolution and approximately 2.9~ms at $1920 \times 1080$ resolution.

\end{multicols}

\noindent
\begin{minipage}{\textwidth}
    \centering
    \includegraphics[page=1, width=0.76\linewidth]{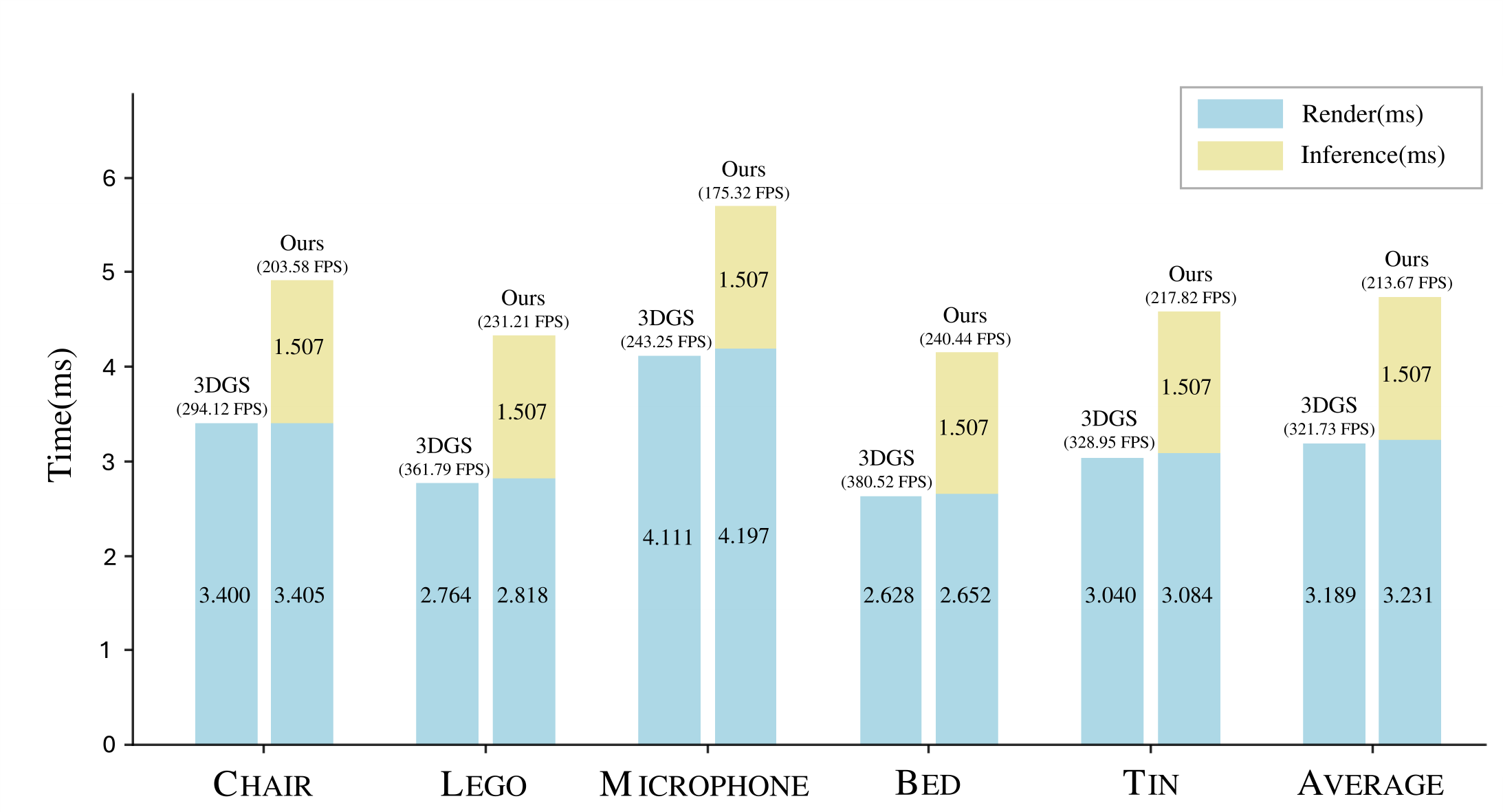}
    \captionof{figure}{\textbf{Runtime performance comparison} at $800 \times 800$ resolution. In addition to the small overhead of generating two auxiliary feature maps during rendering, GS-Filter introduces approximately 1.5~ms of network inference time across the evaluated scenes.}
    \label{fig:experiments_time_800p}

    \vspace{12pt}
    \includegraphics[page=2, width=0.76\linewidth]{supplement/figures/experiments_timecost.pdf}
    \captionof{figure}{\textbf{Runtime performance comparison} at $1920 \times 1080$ resolution. In addition to the small overhead of generating two auxiliary feature maps during rendering, GS-Filter introduces approximately 2.9~ms of network inference time across the evaluated scenes.}
    \label{fig:experiments_time_1080p}
\end{minipage}